\documentclass[11pt,letterpaper]{article}
\usepackage[top=0.72in,bottom=0.72in,left=0.80in,right=0.80in]{geometry}
\usepackage[T1]{fontenc}
\usepackage{lmodern,amsmath,amssymb,bm,microtype}
\usepackage{tikz}
\usetikzlibrary{arrows.meta,decorations.markings,calc}
\usepackage{caption}
\usepackage{fancyhdr}
\usepackage[section]{placeins}
\usepackage[hidelinks]{hyperref}
\usepackage{needspace,tabularx,booktabs,array}
\definecolor{loopblue}{RGB}{28,78,112}
\definecolor{loopred}{RGB}{0,110,111}
\definecolor{inkgray}{RGB}{85,85,85}
\definecolor{loopred}{RGB}{190,35,40}
\tikzset{loopedge/.style={very thick,postaction={decorate},decoration={markings,mark=at position .55 with {\arrow{Stealth[length=2.5mm]}}}},loopaxis/.style={gray!75,-{Stealth[length=2mm]},thin},vertex/.style={circle,fill=loopblue,inner sep=1.5pt}}
\allowdisplaybreaks[1]

\title{\vspace{-1.2em}
\textbf{Geometric Constraints on Hamiltonians in
Affine Holonomy Group Quantization}}
\author{Santiago Garc\'ia}
\date{December 2026}
\begin{document}
\maketitle
\thispagestyle{plain}
\begin{abstract}

Affine Holonomy Group Quantization (AHGQ) separates
the Hamiltonian of a pricing model into a fixed
Gaussian contribution and a complementary contribution
represented by scalar holonomy. We show how geometric
conditions on this holonomy characterize different
classes of Hamiltonians through their curvature
structures.

Translation invariance of coordinate--time rectangles
and of pairs of oppositely oriented momentum--time
rectangles selects affine coordinate dependence and
quadratic momentum dependence, respectively.
For continuous diffusion dynamics, contractivity of
the total momentum-pair holonomy is equivalent to
nonnegative diffusion covariance.

Relaxing coordinate translation invariance allows
general state-dependent diffusions. Positive weighted
finite spatial translations generate jump Hamiltonians,
while their compensated limit recovers the
L\'evy--Khintchine form and its state-dependent
extension within the real exponential moment domain.

These constructions accommodate different classes of
financial dynamics within the same Gaussian group,
central extension and spatial horizontality conditions.
Their distinguishing geometric features are encoded
in the complementary holonomy and its associated
curvature.

\end{abstract}

\section{Introduction}

In the original AHGQ paper \cite{AHGQ}, the Hamiltonian
coefficient $C$ of an affine pricing model is separated
into a Gaussian contribution $C_s$ and a complementary
contribution $C_H$. The Gaussian contribution determines
a finite-dimensional symplectic Lie group, while the
complementary contribution is represented through
scalar holonomy.

This separation raises a natural question: to what
extent can the functional form of the complementary
Hamiltonian be characterized by geometric conditions
on its holonomy?

In this note, we show that the selection of a
complementary Hamiltonian can be understood as the
selection of a curvature structure relative to the
fixed Gaussian geometry. Closed-loop holonomies
provide geometric probes of the curvature and its
variation, allowing conditions on translation
invariance and contractivity to be formulated
independently of a particular financial model.

The geometric conditions considered here involve
translation invariance of the complementary holonomy
and contractivity of the total holonomy. These
conditions restrict the admissible Hamiltonians
while retaining the underlying Gaussian group
and its invariant structures.

We recall only the AHGQ ingredients needed below.
For the full group law, invariant fields and
construction of the affine pricing operator, we refer
to \cite{AHGQ}.

Write $\mathbf{a}=(\mathbf{x}^T,\mathbf{p}^T)^T\in\mathbb R^{2d}$, with $\mathbf{x},\mathbf{p}\in\mathbb R^d$ the coordinate and momentum vectors, respectively. The extended phase space, including time, has dimension $2d+1$. The Gaussian Lie group has a positive real
central fiber, parametrized by $\zeta\in\mathbb R_+$,
rather than a phase-valued $U(1)$ fiber
\cite{AHGQ,Garcia21,Aldaya,Woodhouse}.
Its additive symplectic cocycle is
\begin{equation}\label{eq:cocycle}
\epsilon^s(t,\mathbf{a}',\mathbf{a})=\tfrac12(M_s(t)\mathbf{a}')^TJ\mathbf{a},
\qquad
J=\begin{pmatrix}0&I\\-I&0\end{pmatrix},
\end{equation}
where the Gaussian symplectic transport is
\[
M_s(t)=\exp\left[
t\begin{pmatrix}
-B & -A_0\\
0 & B^T
\end{pmatrix}
\right].
\]
Here $A_0$ is a fixed symmetric positive semidefinite
matrix and $B$ a fixed real matrix. The multiplicative
central factor is $\exp(\epsilon^s)$.

The Gaussian Cartan form is
\begin{equation}\label{eq:gaussian}
\Theta_s=\frac{d\zeta}{\zeta}
+\tfrac12(\mathbf{p}^Td\mathbf{x}-\mathbf{x}^Td\mathbf{p})+C_s(\mathbf{p},\mathbf{x})\,dt,
\qquad
C_s(\mathbf{p},\mathbf{x})=\tfrac12\mathbf{p}^TA_0\mathbf{p}+\mathbf{x}^TB^T\mathbf{p}.
\end{equation}
The positive real character of the total holonomy
allows sign conditions on curvature fluxes to be
expressed as contractivity inequalities. The jump
construction is based on positive weighted averages
of finite coordinate translations.

We investigate how different geometric conditions
characterize affine and general continuous diffusions,
finite-activity jumps and their compensated L\'evy
limit. The analysis concerns the functional classes
of Hamiltonians and their local admissibility
conditions, with all loops restricted to the relevant
coordinate and momentum domains.

\section{Complementary holonomy $\mathcal H_H[\gamma]$}
We require that the complementary holonomy preserve the spatial
horizontality conditions of the Gaussian geometry: at fixed time, the horizontal directions defined by
the Gaussian Cartan form $\Theta_s$ remain unchanged and 
the complementary transport acts only in the time direction. Consequently, the difference between the full and Gaussian
Cartan forms must be proportional to $dt$. Assuming time
homogeneity, we write
\begin{equation}\label{eq:full}
\Theta_C=\Theta_s+\Theta_H,\qquad \Theta_H=C_H(\mathbf{p},\mathbf{x})\,dt,
\qquad C=C_s+C_H.
\end{equation}
For the same base path and in the same frame, the full and Gaussian transport factors satisfy
\begin{equation}\label{eq:ratio}
\mathcal H_C[\gamma]=\mathcal H_s[\gamma]\mathcal H_H[\gamma],\qquad
\mathcal H_H[\gamma]=\exp\left(-\int_\gamma C_H(\mathbf{p},\mathbf{x})\,dt\right).
\end{equation}
Thus complementary holonomy represents the ratio of the full transport to the Gaussian transport. It is one on fixed-time paths, and is $e^{-\tau C_H(\mathbf{p},\mathbf{x})}$ on a time segment of length $\tau$ at fixed $\mathbf{x},\mathbf{p}$. These factors multiply under concatenation and invert upon path reversal. For a more general description of path transport see \cite{SW}. 

A gauge transformation corresponds to a local change of
the central coordinate,
$\zeta\mapsto e^{\chi(t,\mathbf{x},\mathbf{p})}\zeta$.
The curvature and closed-loop holonomy are invariant
under such $\mathbb R_+$ gauge transformations.
The complementary connection $\Theta_H=C_H\,dt$, being the
difference between the full and Gaussian connections,
is also invariant when both connections undergo the
same gauge transformation.

We investigate the curvature of the complementary
connection $\Theta_H=C_H(\mathbf{p},\mathbf{x})\,dt$ through its
closed-loop holonomies. The curvature is given by
\begin{equation}
\omega_H=d\Theta_H
=\sum_i \frac{\partial C_H}{\partial x_i}\,dx_i\wedge dt
+\sum_i \frac{\partial C_H}{\partial p_i}\,dp_i\wedge dt.
\end{equation}
Rectangular loops in the coordinate--time and
momentum--time planes probe the corresponding curvature
components, while combinations of neighboring loops
with opposite orientations probe their variation.

By comparing identical loops at different points in
phase space, we impose homogeneity and sign conditions
on the curvature and its variation, thereby restricting
the functional form of $C_H$. We assume that $C_H$ is sufficiently smooth and that
the loops always lie within the phase-space domain under
consideration.

The rectangular loops considered below are local probes of the complementary curvature in the extended phase space. Each loop is specified by a base point $(\mathbf{p},\mathbf{x})$, a displacement in either the coordinate or momentum direction, and a time interval $\tau$. In a coordinate--time rectangle, the momentum is held fixed along the loop, whereas in a momentum--time rectangle, the coordinate is held fixed. These fixed values are local to each loop and may vary from one loop to another. Translation invariance is investigated by comparing loops of identical shape and orientation at different base points in phase space.

\begin{table}[!htbp]
\centering\small
\begin{tabularx}{0.97\linewidth}{@{}>{\raggedright\arraybackslash}p{0.36\linewidth}>{\raggedright\arraybackslash}X@{}}
\toprule
AHGQ condition & Geometric interpretation\\
\midrule
Coordinate rectangle & Measures coordinate--time curvature.\\
Translation invariance of coordinate rectangle & Coordinate--time curvature is independent of coordinate.\\
Momentum rectangle & Measures momentum--time curvature.\\
Oppositely oriented momentum rectangles & Measure variation of momentum--time curvature.\\
Translation invariance of momentum pair & Momentum derivative of curvature is independent of momentum.\\
Contractivity of the momentum pair & Selects nonnegative total momentum Hessian.\\
\bottomrule
\end{tabularx}
\caption{Geometric interpretation of the loop conditions used in this note.}
\label{tab:geominterp}
\end{table}

\FloatBarrier
\section{Translation invariance of the coordinate rectangle}
\label{sec:xloop}

At fixed momentum $\mathbf{p}$, consider a rectangular loop
in the coordinate--time plane, with coordinate
displacement $\mathbf{z}$ and time interval $\tau$, as shown
in Figure~\ref{fig:xloop}. The rectangle lies in the two-dimensional plane spanned by the displacement $\mathbf{z}\in\mathbb R^d$ and the time direction.

\begin{center}
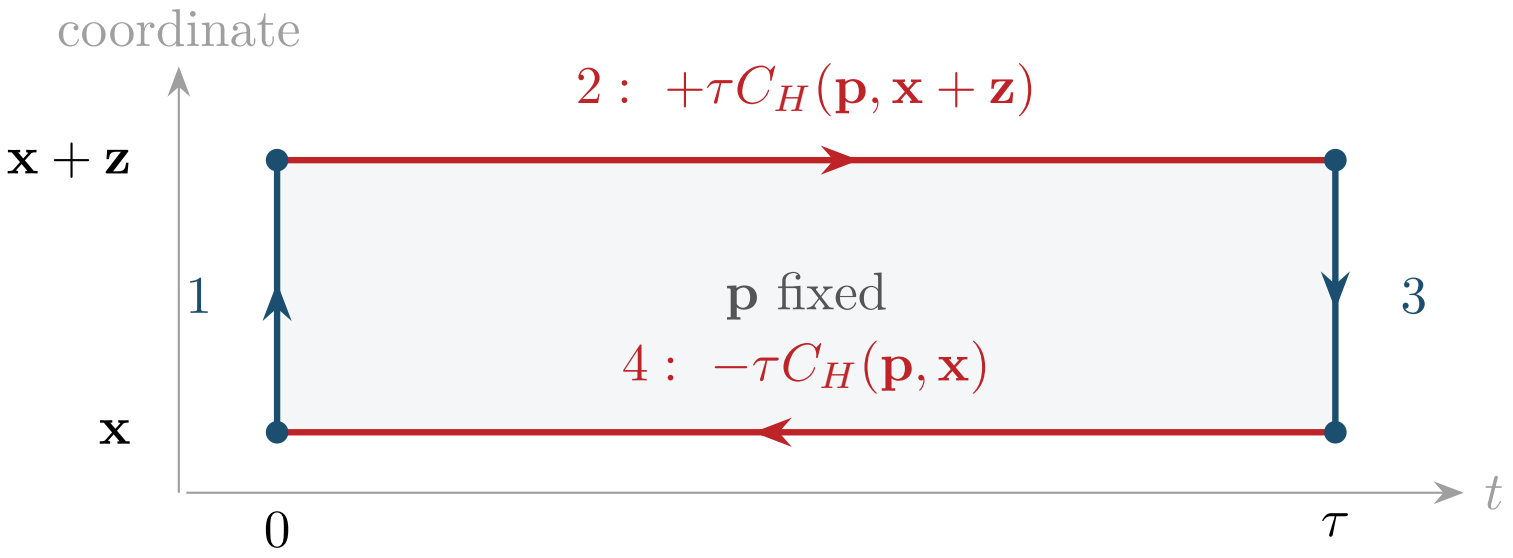

\begin{minipage}{0.97\linewidth}
\centering
\begin{tikzpicture}[x=1cm,y=1cm,font=\small]

\fill[loopblue!5] (0,0) rectangle (7.0,1.8);

\draw[loopaxis] (-.6,-.40)--(7.85,-.40) node[right]{$t$};
\draw[loopaxis] (-.65,-.4)--(-.65,2.42) node[above]{coordinate};

\draw[loopedge,loopblue] (0,0)--(0,1.8)
    node[midway,left=8pt]{$1$};

\draw[loopedge,loopred] (0,1.8)--(7,1.8)
    node[midway,above=4pt]{$2:\ +\tau C_H(\mathbf{p},\mathbf{x}+\mathbf{z})$};

\draw[loopedge,loopblue] (7,1.8)--(7,0)
    node[midway,right=8pt]{$3$};

\draw[loopedge,loopred] (7,0)--(0,0)
    node[midway,above=3pt]{$4:\ -\tau C_H(\mathbf{p},\mathbf{x})$};

\foreach \xx/\yy in {0/0,0/1.8,7/1.8,7/0}
    {\node[vertex] at (\xx,\yy) {};}

\node[anchor=east] at (-.83,0) {$\mathbf{x}$};
\node[anchor=east] at (-.83,1.8) {$\mathbf{x}+\mathbf{z}$};

\node[below] at (0,-.4) {$0$};
\node[below] at (7,-.4) {$\tau$};

\node[inkgray] at (3.5,.9) {$\mathbf{p}$ fixed};

\end{tikzpicture}
\captionof{figure}{Coordinate--time rectangle.
Only the red sides contribute to the complementary
holonomy.}
\label{fig:xloop}

\end{minipage}
\end{center}

The complementary holonomy is
\begin{equation}\label{eq:xhol}
\mathcal H_x(\mathbf{p},\mathbf{x},\mathbf{z};\tau)
=\exp\{-\tau[C_H(\mathbf{p},\mathbf{x}+\mathbf{z})-C_H(\mathbf{p},\mathbf{x})]\}.
\end{equation}

Translation invariance of the coordinate rectangle requires
that $C_H(\mathbf{p},\mathbf{x}+\mathbf{z})-C_H(\mathbf{p},\mathbf{x})$ be independent of $\mathbf{x}$.
In the infinitesimal displacement limit,
\[
C_H(\mathbf{p},\mathbf{x}+\mathbf{z})-C_H(\mathbf{p},\mathbf{x})
=\mathbf{z}^T\nabla_{\mathbf{x}} C_H(\mathbf{p},\mathbf{x})+O(|\mathbf{z}|^2).
\]
Since the displacement direction is arbitrary,
translation invariance implies
\[
\nabla_{\mathbf{x}} C_H(\mathbf{p},\mathbf{x})=\mathbf{R}_H(\mathbf{p}).
\]
Integration over the connected coordinate domain yields
\begin{equation}\label{eq:affine}
C_H(\mathbf{p},\mathbf{x})=F_H(\mathbf{p})+\mathbf{x}^T\mathbf{R}_H(\mathbf{p}).
\end{equation}
Thus, translation invariance
of the coordinate rectangle is equivalent to affine
coordinate dependence of the Hamiltonian.

\section{Translation invariance of the momentum pair}
\label{sec:ploop}

At fixed coordinate $\mathbf{x}$, consider two rectangular loops
in the momentum--time plane with opposite momentum
displacements $+\mathbf{u}$ and $-\mathbf{u}$, as shown in
Figure~\ref{fig:ploop}. Each rectangle lies in the two-dimensional plane spanned by the displacement $\mathbf{u}\in\mathbb R^d$ and the time direction. Their combined logarithmic
holonomy cancels the constant and linear momentum
contributions, probing the variation of the
momentum--time curvature.
\begin{center}
\begin{minipage}{0.97\linewidth}
\centering
\begin{tikzpicture}[x=1cm,y=1cm,font=\small]
\begin{scope}
\fill[loopblue!5] (0,0) rectangle (4.4,1.75);
\draw[loopaxis] (-.48,-.45)--(4.95,-.45) node[right]{$t$};
\draw[loopaxis] (-.48,-.45)--(-.48,2.2) node[above]{momentum};
\draw[loopedge,loopblue] (0,0)--(0,1.75);
\draw[loopedge,loopred] (0,1.75)--(4.4,1.75) node[midway,above=3pt] {$+\tau C_H(\mathbf{p}+\mathbf{u},\mathbf{x})$};
\draw[loopedge,loopblue] (4.4,1.75)--(4.4,0);
\draw[loopedge,loopred] (4.4,0)--(0,0) node[midway,above=3pt] {$-\tau C_H(\mathbf{p},\mathbf{x})$};
\foreach \xx/\yy in {0/0,0/1.75,4.4/1.75,4.4/0}{\node[vertex] at (\xx,\yy) {};}
\node[left] at (-.54,0) {$\mathbf{p}$}; \node[left] at (-.54,1.75) {$\mathbf{p}+\mathbf{u}$};
\node[inkgray] at (2.2,.88) {$\Gamma_+$};
\node[below] at (0,-.45) {$0$};\node[below] at (4.4,-.45) {$\tau$};
\end{scope}
\begin{scope}[xshift=7.5cm]
\fill[loopblue!5] (0,0) rectangle (4.4,1.75);
\draw[loopaxis] (-.48,-.45)--(4.95,-.45) node[right]{$t$};
\draw[loopaxis] (-.48,-.45)--(-.48,2.2) node[above]{momentum};
\draw[loopedge,loopblue] (0,1.75)--(0,0);
\draw[loopedge,loopred] (0,0)--(4.4,0) node[midway,above=3pt] {$+\tau C_H(\mathbf{p}-\mathbf{u},\mathbf{x})$};
\draw[loopedge,loopblue] (4.4,0)--(4.4,1.75);
\draw[loopedge,loopred] (4.4,1.75)--(0,1.75) node[midway,above=3pt] {$-\tau C_H(\mathbf{p},\mathbf{x})$};
\foreach \xx/\yy in {0/0,0/1.75,4.4/1.75,4.4/0}{\node[vertex] at (\xx,\yy) {};}
\node[left] at (-.54,0) {$\mathbf{p}-\mathbf{u}$}; \node[left] at (-.54,1.75) {$\mathbf{p}$};
\node[inkgray] at (2.2,.88) {$\Gamma_-$};
\node[below] at (0,-.45) {$0$};\node[below] at (4.4,-.45) {$\tau$};
\end{scope}
\end{tikzpicture}

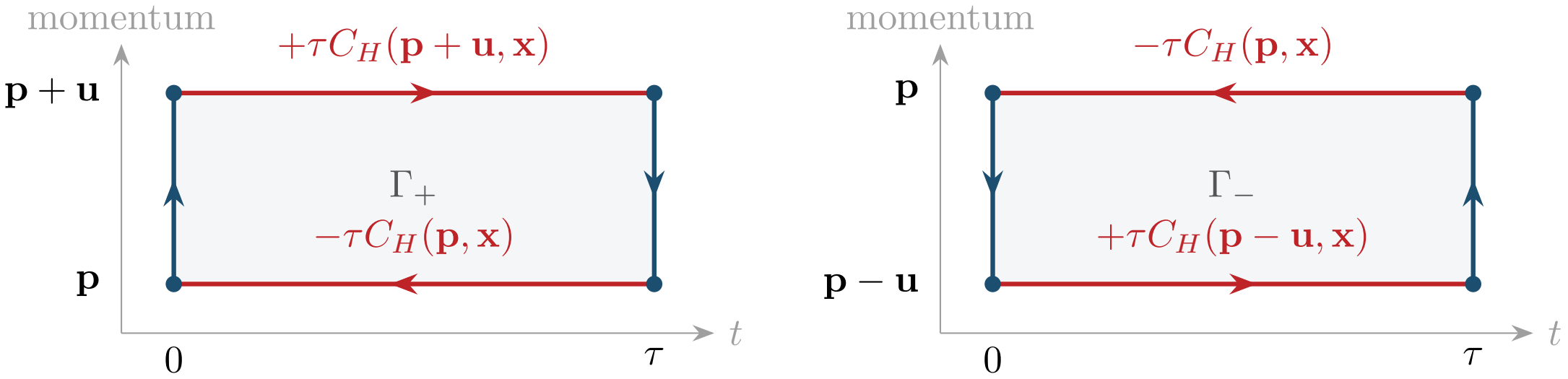
\captionof{figure}{Oppositely oriented momentum--time
rectangles at fixed $\mathbf{x}$, with common base momentum $\mathbf{p}$.}
\label{fig:ploop}
\end{minipage}
\end{center}
The combined complementary holonomy is
\begin{equation}\label{eq:phol}
\mathcal H_{\rm pair}^{H}(\mathbf{p},\mathbf{x},\mathbf{u};\tau)
=\exp\{-\tau[C_H(\mathbf{p}+\mathbf{u},\mathbf{x})+C_H(\mathbf{p}-\mathbf{u},\mathbf{x})-2C_H(\mathbf{p},\mathbf{x})]\}.
\end{equation}

Translation invariance of the momentum pair requires
that the centered difference in the exponent be
independent of $\mathbf{p}$. In the infinitesimal displacement
limit,
\[
C_H(\mathbf{p}+\mathbf{u},\mathbf{x})+C_H(\mathbf{p}-\mathbf{u},\mathbf{x})-2C_H(\mathbf{p},\mathbf{x})
=\mathbf{u}^T\nabla_{\mathbf{p}}^2 C_H(\mathbf{p},\mathbf{x})\mathbf{u}+O(|\mathbf{u}|^4).
\]
Since the displacement direction is arbitrary,
translation invariance implies
\[
\nabla_{\mathbf{p}}^2 C_H(\mathbf{p},\mathbf{x})=A_H(\mathbf{x}),
\]
where $A_H(\mathbf{x})$ is a symmetric matrix.
Integrating twice with respect to momentum yields
\begin{equation}\label{eq:quadratic}
\boxed{C_H(\mathbf{p},\mathbf{x})=
\tfrac12\mathbf{p}^TA_H(\mathbf{x})\mathbf{p}+\mathbf{b}_H(\mathbf{x})^T\mathbf{p}+c_H(\mathbf{x}).}
\end{equation}
Thus, translation invariance
of the momentum pair is equivalent to quadratic
momentum dependence of the Hamiltonian, without
restricting its coordinate dependence.

\section{Contractivity of the momentum pair}
\label{sec:diffusion}

Combining \eqref{eq:affine} and \eqref{eq:quadratic}
gives the general form of the complementary Hamiltonian
satisfying both translation invariance conditions:
\begin{equation}\label{eq:result}
\begin{aligned}
C_H(\mathbf{p},\mathbf{x})={}&\tfrac12\mathbf{p}^T
\left(A_H^0+\sum_{j=1}^d x_jA_j\right)\mathbf{p}\\
&+(\mathbf{b}+B_H\mathbf{x})^T\mathbf{p}+c+\mathbf{d}^T\mathbf{x}.
\end{aligned}
\end{equation}
All coefficients are constant, with $A_H^0$ and $A_j$
symmetric. The geometric conditions determine the
functional form of the Hamiltonian, but not its parameters.
In particular, the additive constant $c$ is invisible
to closed-loop holonomy.

A conservative Markov evolution requires $c=\mathbf{d}^T\mathbf{x}=0$,
whereas pricing dynamics may include discounting or killing.
When choosing the Gaussian reference, the
state-independent quadratic term and the linear
coordinate-dependent drift may be incorporated
into $C_s$, corresponding to $A_H^0=0$ and $B_H=0$.
These are choices of the reference decomposition,
rather than consequences of the geometric conditions.

\paragraph{Covariance admissibility.}
We impose contractivity of the total momentum pair,
with the orientation of Figure~\ref{fig:ploop}:
\begin{equation}\label{eq:positive}
\mathcal H_{\rm pair}^{C}
=e^{-\tau \mathbf{u}^T(A_0+A_H(\mathbf{x}))\mathbf{u}}\leq1
\quad\Longleftrightarrow\quad
A_0+A_H(\mathbf{x})\succeq0,
\end{equation}
for $\tau>0$ and all admissible displacements $\mathbf{u}$.
Thus, contractivity selects nonnegative total diffusion
covariance. The positive real character of the total
holonomy allows this condition to be expressed as
an inequality on its amplitude. Reversing the loop
orientation reverses the inequality.

The positivity condition depends on the state space over
which the total affine covariance
\[
A(\mathbf{x})=A_0+A_H^0+\sum_{j=1}^d x_jA_j
\]
must remain positive semidefinite.

If the state space is $\mathbb R^d$, each coordinate $x_j$
can take arbitrarily large positive and negative values.
Consequently, any nonzero matrix $A_j$ would violate
the positivity condition for some $x_j$. The covariance
must therefore be constant.

If instead the state space is
$E=\mathbb R^n\times\mathbb R_+^m$, the covariance may
depend affinely on the nonnegative coordinates.
Positivity throughout this domain requires
\[
A_0+A_H^0\succeq0,\qquad
A_j=0\quad (1\leq j\leq n),\qquad
A_j\succeq0\quad (n<j\leq n+m).
\]
These conditions ensure covariance positivity throughout
the state space. Boundary preservation and global
existence require further conditions \cite{DFS}.
\subsection{Relaxing translation invariance of the coordinate rectangle}
\label{relax}

Relaxing translation invariance of the coordinate rectangle
while retaining translation invariance of the momentum pair
removes the restriction of affine coordinate dependence.
The argument in Section~\ref{sec:ploop} still applies at
each fixed $\mathbf{x}$, giving
\[
\boxed{C_H(\mathbf{p},\mathbf{x})=
\tfrac12\mathbf{p}^TA_H(\mathbf{x})\mathbf{p}+\mathbf{b}_H(\mathbf{x})^T\mathbf{p}+c_H(\mathbf{x}).}
\]
Unlike in \eqref{eq:result}, the coefficients may now be
arbitrary sufficiently smooth functions of $\mathbf{x}$, with
$A_H(\mathbf{x})$ symmetric.

The total Hamiltonian coefficient is therefore
\[
C(\mathbf{p},\mathbf{x})=C_s(\mathbf{p},\mathbf{x})+C_H(\mathbf{p},\mathbf{x})
=\tfrac12\mathbf{p}^T[A_0+A_H(\mathbf{x})]\mathbf{p}
+[B\mathbf{x}+\mathbf{b}_H(\mathbf{x})]^T\mathbf{p}+c_H(\mathbf{x}).
\]
In AHGQ, under coordinate polarization, with the
coordinate-dependent coefficients placed to the left
of the derivative operators, this gives a general
second-order diffusion operator without modifying
the Gaussian group or its invariant fields.

For conservative Markov dynamics, we require $c_H=0$,
while global existence, boundary compatibility and
stock-forward preservation must be established separately.

\section{Finite jumps in the complementary holonomy}
\label{sec:jumps}

The preceding geometric conditions characterize continuous
diffusion dynamics. We now extend the construction to
finite jumps, corresponding to spatial displacements
$\mathbf{x}\mapsto \mathbf{x}+\mathbf{z}$ occurring at a finite rate, while preserving
the Gaussian spatial horizontality conditions.

We decompose the complementary Hamiltonian as
\[
C_H(\mathbf{p},\mathbf{x})=C_D(\mathbf{p},\mathbf{x})+C_J(\mathbf{p},\mathbf{x}),
\]
where $C_D$ is the continuous contribution of the form
\eqref{eq:quadratic} and $C_J$ accounts for finite jumps.
The corresponding complementary connection is
\[
\Theta_H=(C_D+C_J)\,dt.
\]
For $C_D$, we retain translation invariance of the
momentum pair. For $C_J$, we introduce a different
geometric construction based on positive weighted
averages of finite spatial translations. As we shall see,
this generates a different momentum dependence of the
curvature without modifying the underlying Gaussian
geometry.

\subsection{Finite spatial translations}

At fixed time, consider the coordinate and momentum
translations $\mathbf{a}_{\mathbf{z}}=(\mathbf{z},0)^T$ and $\mathbf{a}_{\mathbf{p}}=(0,\mathbf{p})^T$.
The symplectic cocycle \eqref{eq:cocycle} gives the
central commutator factor
\[
\exp\left[
\epsilon^s(0,\mathbf{a}_{\mathbf{z}},\mathbf{a}_{\mathbf{p}})-\epsilon^s(0,\mathbf{a}_{\mathbf{p}},\mathbf{a}_{\mathbf{z}})
\right]=e^{\mathbf{p}^T\mathbf{z}}.
\]
The same factor appears under a finite coordinate
translation of an exponential observable:
\[
e^{\mathbf{p}^T(\mathbf{x}+\mathbf{z})}=e^{\mathbf{p}^T\mathbf{z}}e^{\mathbf{p}^T\mathbf{x}}.
\]
Since the complementary connection $\Theta_H=C_H\,dt$
vanishes along fixed-time paths, the exponential
translation factor is not itself a complementary
holonomy. To describe jump dynamics, we consider
positive weighted averages of finite spatial
translations over a short time interval. In the
following subsection, we determine the jump
contribution to the complementary Hamiltonian by
requiring its temporal transport, in the inverse
holonomy convention, to reproduce this average
response to first order in time.


\subsection{Construction of the jump holonomy}

Let $\lambda(\mathbf{x})\geq0$ be the jump rate at coordinate $\mathbf{x}$
and $\mu_{\mathbf{x}}(d\mathbf{z})$ the probability distribution of the
displacement $\mathbf{z}\ne0$. The corresponding jump rate measure is
\[
k_{\mathbf{x}}(d\mathbf{z})=\lambda(\mathbf{x})\mu_{\mathbf{x}}(d\mathbf{z}),\qquad
\int k_{\mathbf{x}}(d\mathbf{z})=\lambda(\mathbf{x}).
\]
Both the jump rate and displacement distribution are
model inputs and may depend on the coordinate $\mathbf{x}$.
We assume sufficient smoothness in $\mathbf{x}$ and finiteness
of the exponential moments used below. For the
interpretation of finite jump rates, see \cite{ContTankov}.

Over a short time interval $\tau$, with
$\tau\lambda(\mathbf{x})\leq1$, we assign the weight
$1-\tau\lambda(\mathbf{x})$ to the no-jump outcome and the
measure $\tau k_{\mathbf{x}}(d\mathbf{z})$ to a jump with displacement $\mathbf{z}$.
These weights are nonnegative and have total mass one.
The corresponding translation factors are $1$ and
$e^{\mathbf{p}^T\mathbf{z}}$, respectively, as illustrated in
Figure~\ref{fig:jump}.

\begin{center}
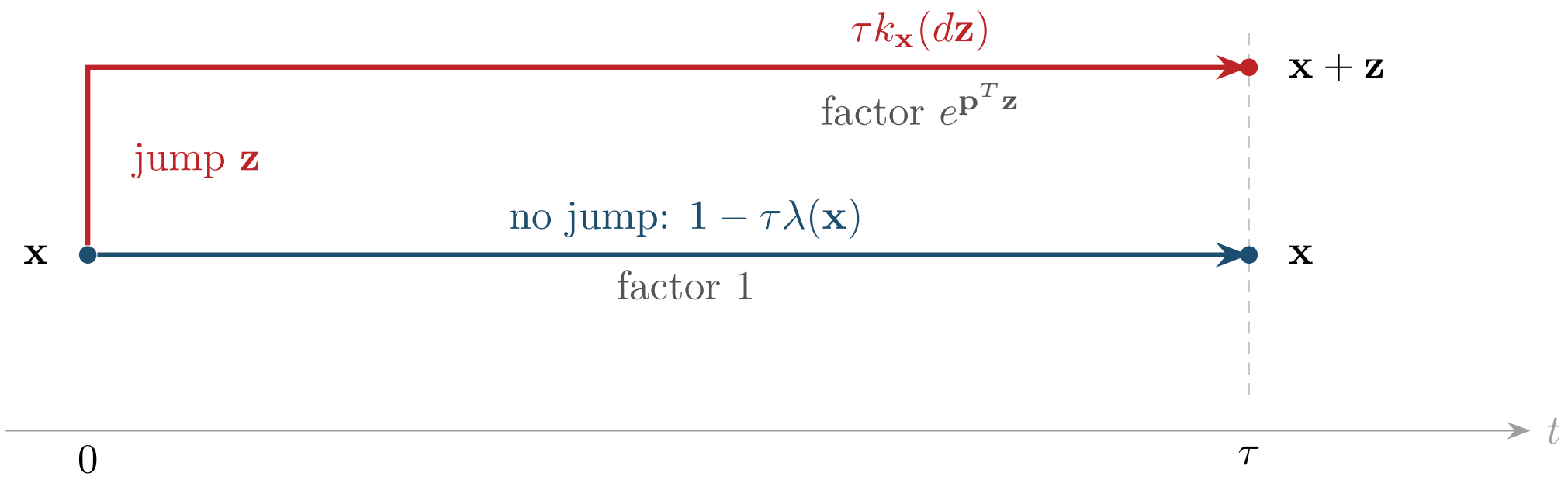

\begin{minipage}{0.97\linewidth}
\centering

\begin{tikzpicture}[x=1cm,y=1cm,font=\small]

\draw[loopaxis] (-.7,-.55)--(12.3,-.55)
    node[right]{$t$};

\node[below] at (0,-.55) {$0$};
\node[below] at (9.9,-.55) {$\tau$};

\draw[gray!45,densely dashed]
    (9.9,-.25)--(9.9,2.9);

\node[vertex] (start) at (0,.95) {};

\node[anchor=east] at (-.20,.95) {$\mathbf{x}$};

\draw[loopblue,very thick,-{Stealth[length=2.8mm]}]
    (start)--(9.9,.95);

\node[vertex] at (9.9,.95) {};

\node[anchor=west] at (10.1,.95) {$\mathbf{x}$};

\node[above,loopblue] at (5.1,.95)
    {no jump: $1-\tau\lambda(\mathbf{x})$};

\node[below,inkgray] at (5.1,.95)
    {factor $1$};

\draw[loopred,very thick,-{Stealth[length=2.8mm]}]
    (start)--(0,2.55)--(9.9,2.55);

\node[circle,fill=loopred,inner sep=1.5pt]
    at (9.9,2.55) {};

\node[anchor=west] at (10.1,2.55) {$\mathbf{x}+\mathbf{z}$};

\node[anchor=west,loopred] at (.25,1.75)
    {jump $\mathbf{z}$};

\node[above,loopred] at (7.1,2.55)
    {$\tau k_{\mathbf{x}}(d\mathbf{z})$};

\node[below,inkgray] at (7.1,2.55)
    {factor $e^{\mathbf{p}^T\mathbf{z}}$};

\end{tikzpicture}

\captionof{figure}{Elementary jump step at fixed momentum
$\mathbf{p}$, showing the no-jump and finite-displacement outcomes
with their corresponding weights and translation factors.}
\label{fig:jump}

\end{minipage}
\end{center}

The weighted average of the translation factors is
\begin{equation}
\begin{aligned}
w_{\tau,\mathbf{x}}(\mathbf{p})
&=(1-\tau\lambda(\mathbf{x}))\cdot1
+\tau\int e^{\mathbf{p}^T\mathbf{z}}\,k_{\mathbf{x}}(d\mathbf{z})\\
&=1+\tau\int(e^{\mathbf{p}^T\mathbf{z}}-1)\,k_{\mathbf{x}}(d\mathbf{z}).
\end{aligned}
\end{equation}

We incorporate the average effect of finite spatial
translations into the complementary connection through
the jump contribution $\Theta_J=C_J(\mathbf{p},\mathbf{x})\,dt$.

Equation~\eqref{eq:ratio} gives the horizontal scalar
transport $e^{-\tau C_J(\mathbf{p},\mathbf{x})}$. Consistently with the
AHGQ convention for continuous dynamics, we associate
the evolution of exponential observables with the
inverse horizontal transport $e^{\tau C_J(\mathbf{p},\mathbf{x})}$.
We require this amplitude to reproduce the weighted
translation response to first order in $\tau$.
At fixed $\mathbf{p}$ and $\mathbf{x}$,
\[
e^{\tau C_J(\mathbf{p},\mathbf{x})}
=1+\tau C_J(\mathbf{p},\mathbf{x})+O(\tau^2).
\]
Comparing the terms proportional to $\tau$, we obtain
\begin{equation}\label{eq:jumpcoefficient}
C_J(\mathbf{p},\mathbf{x})=\int(e^{\mathbf{p}^T\mathbf{z}}-1)\,k_{\mathbf{x}}(d\mathbf{z}).
\end{equation}

The finite-translation construction thus determines
the momentum dependence of $C_J$ for a given jump
rate measure. The corresponding contribution to
the curvature is
\[
\omega_J=d\Theta_J=dC_J\wedge dt.
\]
Unlike the continuous diffusion contribution, the
momentum--time curvature of the jump contribution
generally depends nonlinearly on momentum.


\subsection{Relaxing translation invariance of the momentum pair}

Substituting \eqref{eq:jumpcoefficient} into the centered
momentum difference gives
\begin{equation}\label{eq:jumpdifference}
\begin{aligned}
D_{\mathbf{u}}(\mathbf{p},\mathbf{x})
&=C_J(\mathbf{p}+\mathbf{u},\mathbf{x})+C_J(\mathbf{p}-\mathbf{u},\mathbf{x})-2C_J(\mathbf{p},\mathbf{x})\\
&=2\int e^{\mathbf{p}^T\mathbf{z}}[\cosh(\mathbf{u}^T\mathbf{z})-1]\,k_{\mathbf{x}}(d\mathbf{z}).
\end{aligned}
\end{equation}
Unlike the continuous contribution $\mathbf{u}^TA_H(\mathbf{x})\mathbf{u}$,
the jump contribution depends on the momentum $\mathbf{p}$.
Nevertheless, since $e^{\mathbf{p}^T\mathbf{z}}>0$ and
$\cosh(\mathbf{u}^T\mathbf{z})-1\geq0$, integration with respect to
the nonnegative jump rate measure $k_{\mathbf{x}}(d\mathbf{z})$ gives
$D_{\mathbf{u}}(\mathbf{p},\mathbf{x})\geq0$.

For any nonzero jump rate measure, we can choose a
displacement $\mathbf{u}$ such that $\mathbf{u}^T\mathbf{z}\ne0$ on a set of
positive measure. For sufficiently small $\varepsilon\ne0$,
\[
\begin{aligned}
&D_{\mathbf{u}}(\mathbf{p}+\varepsilon \mathbf{u},\mathbf{x})+D_{\mathbf{u}}(\mathbf{p}-\varepsilon \mathbf{u},\mathbf{x})
-2D_{\mathbf{u}}(\mathbf{p},\mathbf{x})\\
&=4\int e^{\mathbf{p}^T\mathbf{z}}[\cosh(\mathbf{u}^T\mathbf{z})-1]
[\cosh(\varepsilon \mathbf{u}^T\mathbf{z})-1]\,k_{\mathbf{x}}(d\mathbf{z})>0.
\end{aligned}
\]
If $D_{\mathbf{u}}(\mathbf{p},\mathbf{x})$ were independent of the base momentum $\mathbf{p}$,
its centered momentum difference would vanish.
The strict positivity of the above expression shows
that this is impossible for a nonzero jump rate measure
when translation invariance is required in every
momentum direction. Thus, jump dynamics require
relaxing translation invariance of the momentum pair,
while remaining compatible with its contractivity.

For the total Hamiltonian $C=C_s+C_D+C_J$, the
paired holonomy is
\[
\mathcal H_{\rm pair}^{C}
=\exp\{-\tau[\mathbf{u}^TA(\mathbf{x})\mathbf{u}+D_{\mathbf{u}}(\mathbf{p},\mathbf{x})]\},
\qquad A(\mathbf{x})=A_0+A_H(\mathbf{x}).
\]
A positive semidefinite covariance $A(\mathbf{x})$ and a
positive jump rate measure ensure contractivity.
The converse does not hold, since the positive jump
contribution may compensate for a negative diffusion
contribution. These two positivity conditions must
therefore be imposed independently.

Translation invariance of the coordinate rectangle
may be retained independently, by requiring affine
coordinate dependence of $C_D$ and $k_{\mathbf{x}}$.

\subsection{Stock-forward compensation}
Consider jumps in the log-stock coordinate $x_S$, with
corresponding momentum $p_S$ and scalar displacement $z$.
Since a jump changes the stock price by the relative
amount $e^z-1$, preserving the carry of the continuous
dynamics requires subtracting the linear momentum term
\[
p_S\int(e^z-1)\,k_{\mathbf{x}}(dz).
\]
The resulting complementary Hamiltonian is
\begin{equation}\label{eq:jumpfinal}
\begin{aligned}
C_H(\mathbf{p},\mathbf{x})={}&\tfrac12\mathbf{p}^TA_H(\mathbf{x})\mathbf{p}+\mathbf{b}_H(\mathbf{x})^T\mathbf{p}+c_H(\mathbf{x})\\
&+\int[e^{p_Sz}-1-p_S(e^z-1)]\,k_{\mathbf{x}}(dz).
\end{aligned}
\end{equation}
Here $\mathbf{b}_H(\mathbf{x})$ denotes the continuous drift adjustment
before jump compensation.

Since $x_S=\log S$, the exponential observable
$e^{p_Sx_S}=S^{p_S}$ represents the stock price
itself when $p_S=1$. The compensator ensures that
the jump contribution vanishes at $p_S=1$, leaving
the instantaneous expected stock return unchanged.
At $p_S=0$, the observable is the constant function
$1$, and the vanishing jump contribution preserves
probability normalization.
This construction requires
$\int e^z k_{\mathbf{x}}(dz)<\infty$, while the global martingale
property must be established separately \cite{KRM,MMKS}.

\section{Extension to L\'evy dynamics}\label{sec:levy}

The finite-jump construction of Section~\ref{sec:jumps}
can be extended to infinitely many small jumps without
introducing a new geometric structure. We replace the
finite rate measure by a positive L\'evy measure
$\nu_{\mathbf{x}}(d\mathbf{z})$ on nonzero displacements, satisfying
\[
\int \min(1,|\mathbf{z}|^2)\,\nu_{\mathbf{x}}(d\mathbf{z})<\infty.
\]
The total mass may now be infinite. We assume that the
required real exponential moments of large jumps exist
\cite{Schilling,ContTankov}. L\'evy dynamics without such
moments are outside the scope of the real holonomy
conditions considered here.

Introducing a minimum jump size $\varepsilon>0$ reduces
the construction to the finite-jump case, with
\[
C_J^{(\varepsilon)}(\mathbf{p},\mathbf{x})
=\int_{|\mathbf{z}|>\varepsilon}(e^{\mathbf{p}^T\mathbf{z}}-1)\,\nu_{\mathbf{x}}(d\mathbf{z}).
\]
As $\varepsilon\to0$, the linear term $\mathbf{p}^T\mathbf{z}$ may cause
a divergence. We compensate for this term at small
displacements through a drift adjustment, giving
\[
\widetilde C_J^{(\varepsilon)}(\mathbf{p},\mathbf{x})
=\int_{|\mathbf{z}|>\varepsilon}
[e^{\mathbf{p}^T\mathbf{z}}-1-\mathbf{p}^T\mathbf{z}\,\mathbf1_{\{|\mathbf{z}|\leq1\}}]
\,\nu_{\mathbf{x}}(d\mathbf{z}).
\]
Since
\[
e^{\mathbf{p}^T\mathbf{z}}-1-\mathbf{p}^T\mathbf{z}
=\tfrac12(\mathbf{p}^T\mathbf{z})^2+O(|\mathbf{z}|^3),
\]
the L\'evy measure condition ensures convergence as
$\varepsilon\to0$. The complementary Hamiltonian becomes
\begin{equation}\label{eq:levyfinal}
\begin{aligned}
C_H(\mathbf{p},\mathbf{x})={}&\tfrac12\mathbf{p}^TA_H(\mathbf{x})\mathbf{p}+\mathbf{b}_H(\mathbf{x})^T\mathbf{p}+c_H(\mathbf{x})\\
&+\int[e^{\mathbf{p}^T\mathbf{z}}-1-\mathbf{p}^T\mathbf{z}\,\mathbf1_{\{|\mathbf{z}|\leq1\}}]
\,\nu_{\mathbf{x}}(d\mathbf{z}).
\end{aligned}
\end{equation}
Here $\mathbf{b}_H(\mathbf{x})$ is the drift coefficient associated
with the indicated truncation convention.
Adding $C_s$ recovers the L\'evy--Khintchine
cumulant for state-independent total coefficients and
jump measure, with $c_H=0$, and more generally the
corresponding state-dependent L\'evy-type symbol.

Under coordinate polarization, the total Hamiltonian
acting on a sufficiently smooth function $f$ becomes
\[
\begin{aligned}
&\tfrac12(A_0+A_H(\mathbf{x})):\nabla^2 f(\mathbf{x})
+(B\mathbf{x}+\mathbf{b}_H(\mathbf{x}))^T\nabla f(\mathbf{x})+c_H(\mathbf{x})f(\mathbf{x})\\
&\quad+\int[f(\mathbf{x}+\mathbf{z})-f(\mathbf{x})
-\mathbf1_{\{|\mathbf{z}|\leq1\}}\mathbf{z}^T\nabla f(\mathbf{x})]\,\nu_{\mathbf{x}}(d\mathbf{z}).
\end{aligned}
\]
The colon denotes contraction over the matrix indices.
Since the small-jump compensation is linear in momentum,
it leaves the centered difference
\eqref{eq:jumpdifference} unchanged, with $k_{\mathbf{x}}$ replaced
by $\nu_{\mathbf{x}}$. The geometric conditions established for
finite jumps therefore extend to L\'evy dynamics within
the interior of the real exponential moment domain,
defined by
\[
\mathcal D_{\mathbf{x}}=
\left\{\mathbf{p}\in\mathbb R^d:
\int_{|\mathbf{z}|>1}e^{\mathbf{p}^T\mathbf{z}}\,\nu_{\mathbf{x}}(d\mathbf{z})<\infty\right\}.
\]
We restrict the curvature construction to the interior
of $\mathcal D_{\mathbf{x}}$, assuming sufficient local regularity
to differentiate the compensated integral with respect
to the coordinates and momentum. All loops and momentum
displacements must remain within the corresponding
exponential moment domain.

For jumps in the log-stock coordinate (with scalar displacement $z$), small-jump
compensation ensures convergence, whereas stock-forward
compensation preserves the instantaneous expected stock
return. Starting from \eqref{eq:levyfinal}, the remaining
stock-forward adjustment is
\[
-p_S\int[e^z-1-z\mathbf1_{\{|z|\leq1\}}]\,\nu_{\mathbf{x}}(dz).
\]
This stock-forward compensation requires the
exponential moment
\[
\int_{|z|>1}e^z\,\nu_{\mathbf{x}}(dz)<\infty.
\]
Combining both compensators recovers the jump integrand
in \eqref{eq:jumpfinal}, with $k_{\mathbf{x}}$ replaced by $\nu_{\mathbf{x}}$.
The resulting integrand is quadratic at small $z$ and
vanishes at $p_S=0$ and $p_S=1$, as required for
probability normalization and preservation of the
instantaneous expected stock return. Global existence
and the true martingale property must still be
established separately.

Within the real exponential moment domain, the
extension to L\'evy dynamics requires no new geometric
structure: the complementary connection and its
curvature are obtained through the compensated limit
of the finite-translation construction.

\newpage

\section{Summary of Hamiltonian classes and curvature structures}
The following tables summarize the Hamiltonian classes
and their associated curvature structures, obtained
through geometric conditions on holonomy and the
construction based on weighted finite translations.
In all cases, the total Hamiltonian coefficient is
$C=C_s+C_H$, with the Gaussian group, its central extension
and its spatial horizontality conditions unchanged.

\begin{center}
\small
\renewcommand{\arraystretch}{1.18}

\begin{tabularx}{\linewidth}
{@{}>{\raggedright\arraybackslash}p{0.57\linewidth}
>{\raggedright\arraybackslash}X@{}}

\toprule

\textbf{Complementary Hamiltonian coefficient $C_H(\mathbf{p},\mathbf{x})$}
& \textbf{Geometric conditions}\\

\midrule

\multicolumn{2}{@{}l}{\textbf{Affine diffusion}}\\[-1pt]

\multicolumn{1}{@{}p{0.57\linewidth}}{\raggedright
$\displaystyle C_H=
\tfrac12\mathbf{p}^T\big(A_H^0+\sum_j x_jA_j\big)\mathbf{p}$\newline
$\displaystyle\phantom{C_H={}}
+(\mathbf{b}+B_H\mathbf{x})^T\mathbf{p}+c+\mathbf{d}^T\mathbf{x}.$}
&
Translation invariance of the coordinate rectangle
and of the momentum pair, together with contractivity
of the total momentum pair.
\\

\addlinespace[3pt]\midrule

\multicolumn{2}{@{}l}{\textbf{General continuous diffusion}}\\[-1pt]

\multicolumn{1}{@{}p{0.57\linewidth}}{\raggedright
$\displaystyle C_H=
\tfrac12\mathbf{p}^TA_H(\mathbf{x})\mathbf{p}+\mathbf{b}_H(\mathbf{x})^T\mathbf{p}+c_H(\mathbf{x}).$}
&
Relax translation invariance of the coordinate rectangle
while retaining translation invariance and contractivity
of the momentum pair.
\\

\addlinespace[3pt]\midrule

\multicolumn{2}{@{}l}
{\textbf{Continuous diffusion with finite-activity jumps}}\\[-1pt]

\multicolumn{1}{@{}p{0.57\linewidth}}{\raggedright
$\displaystyle C_H=C_D+C_J,$\newline
$\displaystyle C_D=
\tfrac12\mathbf{p}^TA_H(\mathbf{x})\mathbf{p}+\mathbf{b}_H(\mathbf{x})^T\mathbf{p}+c_H(\mathbf{x}),$\newline
$\displaystyle C_J=\int(e^{\mathbf{p}^T\mathbf{z}}-1)\,k_{\mathbf{x}}(d\mathbf{z}).$}
&
Retain translation invariance of the momentum pair
for $C_D$ only. Construct $C_J$ through positive
weighted finite translations. Nonnegative total
diffusion covariance and a positive jump rate
measure are imposed independently, ensuring
contractivity of the total momentum pair.
Translation invariance of the coordinate rectangle
is optional.
\\

\addlinespace[3pt]\midrule

\multicolumn{2}{@{}l}
{\textbf{Continuous diffusion with infinite-activity L\'evy jumps}}\\[-1pt]

\multicolumn{1}{@{}p{0.57\linewidth}}{\raggedright
$\displaystyle C_H=C_D+C_J,$\newline
$\displaystyle C_D=
\tfrac12\mathbf{p}^TA_H(\mathbf{x})\mathbf{p}+\mathbf{b}_H(\mathbf{x})^T\mathbf{p}+c_H(\mathbf{x}),$\newline
$\displaystyle C_J=\int[e^{\mathbf{p}^T\mathbf{z}}-1
-\mathbf{p}^T\mathbf{z}\,\mathbf1_{\{|\mathbf{z}|\leq1\}}]\nu_{\mathbf{x}}(d\mathbf{z}).$}
&
The geometric conditions for finite-activity jumps
are retained, with $C_J$ obtained through the
compensated small-jump limit within the real
exponential moment domain. Nonnegative total
diffusion covariance and a positive L\'evy measure
are imposed independently.
\\

\bottomrule
\end{tabularx}

\end{center}


The results can also be summarized directly in terms
of the complementary curvature
\[
\omega_H=d\Theta_H=dC_H\wedge dt.
\]

\begin{center}
\small
\renewcommand{\arraystretch}{1.18}

\begin{tabularx}{\linewidth}
{@{}>{\raggedright\arraybackslash}p{0.28\linewidth}
>{\raggedright\arraybackslash}X@{}}

\toprule

\textbf{Hamiltonian class}
& \textbf{Structure of the complementary curvature}\\

\midrule

Affine diffusion
&
The coordinate components are independent of the
coordinates. The momentum components depend
affinely on momentum.
\\

\addlinespace[3pt]

General continuous diffusion
&
The coordinate components may depend on the
coordinates. The momentum components remain
affine in momentum.
\\

\addlinespace[3pt]

Finite-activity jump diffusion
&
The momentum components exhibit nonlinear momentum
dependence arising from positive weighted finite
spatial translations.
\\

\addlinespace[3pt]

Infinite-activity L\'evy jumps
&
The momentum components exhibit nonlinear momentum
dependence obtained through the compensated limit
of finite spatial translations, within the real
exponential moment domain.
\\

\bottomrule
\end{tabularx}

\end{center}

\newpage

\section{Conclusions}

The selection of a Hamiltonian in AHGQ can be
understood as the selection of a curvature structure
relative to the fixed Gaussian geometry. Geometric
conditions on holonomy characterize different
Hamiltonian classes, while their coefficients
and jump measures remain model inputs.

Translation invariance of complementary holonomy
provides a geometric characterization of affine
coordinate dependence and quadratic momentum
dependence. Contractivity of the total momentum-pair
holonomy characterizes covariance admissibility
for continuous diffusion dynamics.

Relaxing the translation invariance conditions
allows more general state-dependent diffusions
and jump dynamics. Positive weighted finite spatial
translations and their compensated limits generate
the jump contributions to the complementary
Hamiltonian.

The positive real character of the holonomy allows
sign conditions on curvature fluxes to be expressed
as contractivity inequalities. Separately, positive
weighted finite spatial translations and their
compensated limits generate the jump contributions
to the complementary Hamiltonian.

Classical stochastic analysis characterizes Markov
generator forms through conditions such as the
positive maximum principle (Courr\`ege's theorem
\cite{Courrege,Schilling}). The present construction
recovers related functional forms through geometric
conditions on holonomy, providing
a different perspective on the selection of
admissible dynamics.

Affine and general continuous diffusions, finite-activity
jumps and infinite-activity L\'evy jumps within the
required real exponential moment domain can all be
accommodated without modifying the Gaussian group,
its central extension or its spatial horizontality
conditions. Their distinguishing geometric features
are encoded in the complementary holonomy and its
associated curvature.

The geometric characterization developed in this work also suggests a statistical extension of AHGQ in which elementary complementary holonomies are treated as interacting configurations. In such a formulation, the effective Hamiltonian would emerge from statistical expectation values of the corresponding curvature observables. This approach opens the possibility of recovering affine Hamiltonians as collective statistical configurations while controlling fluctuations around them. The development of this interacting-holonomy theory is left to subsequent work.


\end{document}